\documentclass[10pt, conference]{IEEEtran}

\usepackage[left=1.62cm,right=1.62cm,top=1.9cm]{geometry}

\IEEEoverridecommandlockouts
\usepackage{tikz}
\usetikzlibrary{arrows.meta, positioning, shapes.geometric, shapes.symbols, fit, backgrounds, calc}
\usepackage{subcaption}
\usepackage{xcolor} 
\usepackage{soul}   
\usepackage{cite}
\usepackage{amsmath,amssymb,amsfonts}
\usepackage{graphicx}
\usepackage{textcomp}
\usepackage{xcolor}
\usepackage{booktabs}
\usepackage{url}
\usepackage[T1]{fontenc}
\usepackage{amsthm}

\def\BibTeX{{\rm B\kern-.05em{\sc i\kern-.025em b}\kern-.08em
    T\kern-.1667em\lower.7ex\hbox{E}\kern-.125emX}}

\begin{document}

\title{Conformal Packet Delay Budget Estimation for TSN–5G Networks}

\author{
\IEEEauthorblockN{Gourav Prateek Sharma}
\IEEEauthorblockA{Dept. of ECE, National Institute of Technology Kurukshetra, India, gourav.sharma@nitkkr.ac.in}
}

\maketitle
\begin{tikzpicture}[remember picture,overlay]
\node[anchor=south,yshift=10pt] at (current page.south) {\fbox{\parbox{\dimexpr\textwidth-\fboxsep-\fboxrule\relax}{\footnotesize \textcopyright~2026 IEEE. Personal use of this material is permitted. Permission from IEEE must be obtained for all other uses, including reprinting/republishing this material for advertising or promotional purposes, creating new collective works, for resale or redistribution to servers or lists, or reuse of any copyrighted component of this work in other works. Accepted at IEEE ANTS 2026.}}};
\end{tikzpicture}

\begin{abstract}
Integrating 5G into Time-Sensitive Networking (TSN) requires the wireless network to expose a packet delay budget (PDB) for TSN schedule computation. A static PDB either over-provisions the schedule or fails to stay reliable as wireless conditions change. We formulate PDB estimation for a mobile TSN-5G endpoint as an epoch-updated quantile estimation problem and propose a conformal prediction based estimator. We show that a condition-agnostic conformal estimator provides only marginal coverage and under-covers after the channel condition changes, and propose a localized variant that conditions its calibration window on the operating condition to restore per-condition coverage. On a 5G delay trace from a simulated warehouse scenario, the localized estimator is the only method meeting the 99.9\% target in every operating condition, while also achieving a lower average delay budget than static allocation.
\end{abstract}


\section{Introduction}
\label{sec:intro}

Industrial Internet of Things (IIoT) applications such as factory automation, autonomous guided vehicles (AGVs), collaborative robotics, and process control require communication networks that provide bounded end-to-end latency, high reliability, and deterministic packet delivery~\cite{sharma2023toward}. Unlike conventional best-effort traffic, many industrial control loops operate with strict timing requirements, where a delayed packet is often as harmful as a lost one. Time-Sensitive Networking (TSN) has emerged as the de facto technology for deterministic communication over Ethernet, using time synchronization, traffic shaping, and scheduled transmission via a Time-Aware Shaper (TAS)~\cite{sharma2023toward}. As industrial deployments increasingly rely on mobile devices, integrating 5G access into TSN networks allows AGVs and robots to participate in time-sensitive industrial communication without being tethered to a fixed wired infrastructure~\cite{aijaz2020private}.

Integrating TSN and 5G is challenging because the two technologies operate under fundamentally different timing assumptions: TSN scheduling assumes bounded, known forwarding delays that can be built into an offline schedule, whereas 5G packet delay is stochastic, driven by wireless channel variation, scheduling decisions, HARQ retransmissions, and user mobility~\cite{egger2025wireless}. To bridge this gap, 3GPP has specified an architecture in which the 5G system is integrated into the TSN domain as a logical TSN bridge, exposing standardized ingress and egress ports so that the TSN control plane can treat it as a single deterministic forwarding element~\cite{3gpp_ts_23_501}. The interface between the two domains is the Packet Delay Budget (PDB), a single delay bound that the 5G system commits to the TSN Centralized Network Controller (CNC), which reserves schedule capacity around it~\cite{3gpp_ts_23_501}. A PDB set too conservatively wastes reserved capacity that could otherwise serve other flows; a PDB set too aggressively causes packets to miss their reserved window under a subsequent shift in channel conditions, resulting in deadline violations~\cite{egger2025end}. For a mobile AGV, such shifts are not incidental but structural: channel quality varies systematically with position as the AGV moves between favorable and adverse radio conditions, so the delay distribution the PDB must bound is itself a function of where the AGV currently is.

A natural response is to adapt the PDB at runtime. However, existing TSN-over-5G approaches largely rely on static PDBs determined during offline planning~\cite{egger2025end}. Frequent schedule recomputation is impractical because schedule synthesis and redistribution are costly relative to packet arrivals~\cite{atallah2019routing}; hence, PDB updates must occur at coarser time scales. Moreover, pooling recent observations across channel conditions can under-cover immediately after a transition to a less favorable condition.

To ensure operational reliability in next-generation wireless systems, recent frameworks have adopted conformal prediction to provide formal runtime guarantees without distributional assumptions~\cite{cohen2023calibrating,simeone2026conformal}. In this paper, we address adaptive PDB estimation using conformal prediction~\cite{vovk2005algorithmic}, which gives finite-sample coverage guarantees. We show that a straightforward conformal estimator, while valid on average, inherits the same blind spot as other pooled adaptive methods when the underlying channel condition changes, and we propose a localized variant that restores a stronger, condition-specific coverage guarantee by conditioning its estimation window on the operating condition itself. Together, these results show that condition-awareness, not just adaptivity, is what makes a conformal PDB estimator reliable in varying wireless environments.

The main contributions of this paper are:
\begin{itemize}
\item We formulate PDB estimation as an epoch-wise quantile estimation problem, with the PDB held fixed within each update interval.

\item We propose a conformal PDB estimator and show that condition-agnostic calibration can under-cover after channel changes, motivating a localized estimator with condition-specific coverage.

\item We evaluate the approach on a simulated warehouse 5G delay trace and show that the localized estimator meets the target reliability in every operating condition while reducing the average PDB relative to static allocation.
\end{itemize}

\section{System Model}
\label{sec:system-model}

\begin{figure*}[t]
\centering
\begin{tikzpicture}[
  xscale=0.9,
  yscale=0.515,
  every node/.style={font=\footnotesize},
  box/.style={draw, rounded corners=2pt, minimum height=0.7cm, align=center, inner sep=4pt},
  ttbox/.style={draw, minimum height=0.7cm, minimum width=0.85cm, fill=gray!40, align=center},
  fivegbox/.style={draw, minimum height=0.7cm, minimum width=0.55cm, fill=blue!12, align=center},
  edgebox/.style={box, fill=gray!15},
  cncbox/.style={box, fill=gray!40, minimum width=2.2cm, minimum height=0.8cm},
  cloudbox/.style={draw, cloud, cloud puffs=11, aspect=1.6, fill=gray!20, minimum width=1.7cm, minimum height=1.1cm, align=center, font=\scriptsize},
  tsncloud/.style={draw, cloud, cloud puffs=13, aspect=2.1, fill=gray!20, minimum width=2.3cm, minimum height=1.25cm, align=center, font=\scriptsize},
  link/.style={thick, -{Stealth[length=5pt]}},
  bidirlink/.style={thick, -},
  dashedlink/.style={thick, dashed, -},
  ctrllink/.style={thick, gray, -{Stealth[length=4pt]}}
]

  \node[cncbox] (cnc) at (4, 3.0) {CNC};
  \node[box, fill=blue!5] (ran) at (4, -0.4) {gNB};

  \node[fivegbox, left=0.6cm of ran] (ue) {UE};
  \node[ttbox, left=0cm of ue] (dstt) {DS-TT};

  \node[fivegbox, right=0.6cm of ran] (cn) {CN};
  \node[ttbox, right=0cm of cn] (nwtt) {NW-TT};

  \node[draw, rounded corners=6pt, line width=0.7pt, inner sep=7pt,
        fit=(dstt) (ue) (ran) (nwtt),
        label={[yshift=-0pt, font=\scriptsize\bfseries]below:Logical 5G-TSN Bridge}] (bridge) {};

  \node[cloudbox, left=0.45cm of dstt] (agv) {AGV\\(TSN Domain)};

  \node[tsncloud, right=0.45cm of nwtt] (tsn) {Wired-backbone \\ (TSN Domain)};
  \node[edgebox, right=0.5cm of tsn] (edgen) {Edge Comp. \\ Node};

  \draw[bidirlink] (agv) -- (dstt);
  \draw[dashedlink] (ue.east) -- (ran.west);
  \draw[bidirlink] (ran) -- (cn);
  \draw[bidirlink] (nwtt) -- (tsn);
  \draw[bidirlink] (tsn) -- (edgen);

  \coordinate (gclDropHeight) at ($(cnc.south) + (0, -0.4)$);
  \coordinate (pdbDropHeight) at ($(cnc.south) + (0, -0.75)$);

  \coordinate (pdbStart) at (cn.north |- bridge.north);
  \coordinate (pdbTarget) at ($(cnc.south) + (0.08, 0)$);
  \draw[ctrllink] (pdbStart) -- (pdbStart |- pdbDropHeight)
                -- node[above, font=\scriptsize, black, pos=1.2] {PDB} (pdbTarget |- pdbDropHeight)
                -- (pdbTarget);

  \coordinate (gclRightTarget) at ($(cnc.south) + (0.45, 0)$);
  \draw[ctrllink] (gclRightTarget) -- (gclRightTarget |- gclDropHeight)
                -- node[above, font=\scriptsize, black, pos=0.4] {GCL} (tsn.north |- gclDropHeight)
                -- (tsn.north);

  \coordinate (gclLeftTarget) at ($(cnc.south) + (-0.5, 0)$);
  \draw[ctrllink] (gclLeftTarget) -- (gclLeftTarget |- gclDropHeight)
                -- node[above, font=\scriptsize, black, pos=0.5] {GCL} (agv.north |- gclDropHeight)
                -- (agv.north);

  \coordinate (flowY) at ($(agv.south) + (0, 2.02)$);
  \draw[very thick, blue!70!black, -{Stealth[length=6pt]}]
        ([xshift=0.5cm]agv.south |- flowY)
        -- node[above, font=\scriptsize\itshape, black, xshift=-0.6cm, yshift=0.-0.1cm] {Uplink Flow}
           ([xshift=-0.2cm]edgen.south |- flowY);
        
  \path (-0.5,4.3) (10.5,-2.5);

\end{tikzpicture}
\caption{Illustration of the integrated 5G-TSN network model: AGV uplink flow to the edge compute node and CNC control signalling.}
\label{fig:tsn-5g}
\end{figure*}
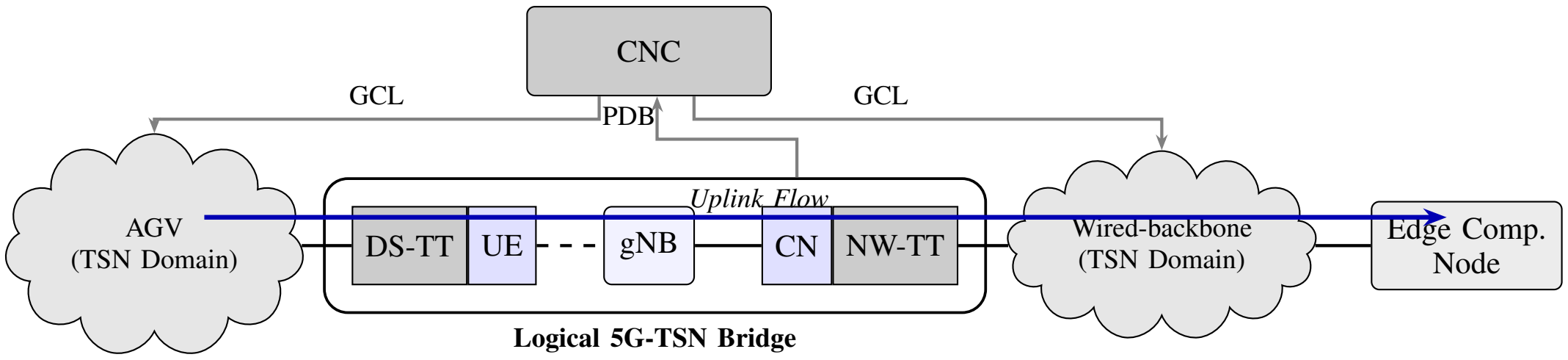

Fig.~\ref{fig:tsn-5g} shows the system model: an AGV communicates over a 5G NR uplink integrated into the TSN domain as a logical bridge via DS-TT and NW-TT~\cite{3gpp_ts_23_501}, with the CNC using the reported PDB as bridge delay when computing GCL schedules.

\subsection{Warehouse Scenario}
\label{ssec:scenario}

An AGV on a 5G NR uplink runs a repeating patrol through a warehouse served by a single gNB, experiencing time-varying path loss as it moves between line-of-sight and non-line-of-sight positions relative to the gNB. The AGV carries a periodic uplink flow of control/telemetry packets generated every $T_p$ and destined for the edge compute node; each packet must reach the edge compute node within a per-flow deadline for the TSN schedule to remain valid. The AGV follows a pre-planned deterministic patrol; its position at any future time, and hence its SINR bin, is therefore known in advance at any epoch boundary. We assume the set of SINR bins $\mathcal{B}_e$ is known at each epoch boundary (valid for planned patrols); unknown routes can use a superset of bins, preserving ~\eqref{eq:lcp-coverage} conservatively. The AGV transmits with fixed power $P_{tx}$; at packet $t$, transmitted from position $(x_t,y_t)$, the channel is characterized by path loss $PL(x_t,y_t)$, giving rise to a time-varying uplink signal-to-interference-plus-noise ratio (SINR)
$s_t$.

\subsection{Delay Model and Conditional PDB}
\label{ssec:delay-pdb}

Uplink packet delay $d_t$ is dominated by the delay in the 5G system, where HARQ retransmissions are the main contributor; a failed transmission is retried over subsequent slots, adding one or more retransmission rounds to the delay. The number of retransmissions depends on $s_t$, so the delay distribution is SINR-dependent. At lower SINR, first-transmission failures become more likely and the delay distribution develops a heavier tail. The 5G System commits a Packet Delay Budget (PDB) $\hat{q}$ per flow to the CNC, which reserves GCL capacity around it; a packet arriving after this reserved window is dropped as a deadline miss. The PDB is therefore the delay bound the schedule reserves to meet the flow's deadline: it must be large enough that packets rarely exceed it, yet small enough that the reserved window does not waste schedule capacity. Since the delay distribution varies with $s_t$, a static PDB must trade reliability against tightness: no single fixed bound can remain both reliable and tight as the AGV moves through regions of differing SINR.

Since the conditional distribution of $d_t$ shifts with radio condition, the PDB must adapt, yet frequent updates are impractical: each change triggers a new CNC schedule re-synthesis. We therefore restrict updates to fixed \emph{epochs} of $\Delta$ packets, holding $\hat{q}_e$ constant within epoch $e$. Epoch-wise updates are not defined in current 3GPP procedures and would require an extension to the bridge-delay reporting mechanism.

\subsection{Problem Formulation}
\label{ssec:formulation}

Let $\{d_t\}_{t=1}^{T}$ denote the delay sequence generated by the patrol of \S\ref{ssec:scenario}, and let $e(t) = \lceil t/\Delta \rceil$ be the epoch containing packet $t$. We discretize the SINR $s_t$ into $M$ bins and let $b(t)$ denote the bin containing $s_t$. As the delay distribution varies with the SINR bin, marginal coverage
\begin{equation}
\label{eq:marginal}
\mathbb{P}\left(d_t \le \hat{q}_{e(t)}\right) \ge 1-\alpha
\end{equation}
is insufficient: it can hold in aggregate while failing systematically in the low-SINR bins where the delay tail is heaviest and a reliable bound matters most. We therefore require the stronger \emph{per-bin} coverage
\begin{equation}
\label{eq:coverage}
\mathbb{P}\left(d_t \le \hat{q}_{e} \,\middle|\, b(t) = b\right) \ge 1-\alpha, \qquad \forall\, b,
\end{equation}
with target $\alpha=0.001$ ($99.9\%$ reliability in every SINR bin).
\section{Conformal PDB Estimation}
\label{sec:conformal}

Conformal Prediction (CP) sets $\hat q_e$ as the maximum delay observed over the $K$ most recent packets prior to epoch $e$, irrespective of channel condition:
\begin{equation}
\hat q_e^{\mathrm{CP}} = \max_{\tau \in W_e} d_\tau, \qquad W_e = \{t : e(t) < e,\ t > t_e - K\},
\label{eq:cp}
\end{equation}
($t_e$ is the first packet of epoch $e$), i.e.,\ the $K$ packets immediately preceding epoch $e$. This is the empirical $K/(K{+}1)$-quantile of $W_e$, and by the conformal coverage lemma~\cite{vovk2005algorithmic}, if $\{d_\tau : \tau \in W_e\} \cup \{d_t\}$ are exchangeable, then $\mathbb{P}(d_t \le \hat q_e^{\mathrm{CP}}) \ge K/(K{+}1)$. CP therefore satisfies the marginal requirement~\eqref{eq:marginal} whenever this exchangeability holds, but not the per-bin requirement~\eqref{eq:coverage}.

Exchangeability fails, however, immediately after a change in channel condition. $W_e$ mixes packets from whatever condition the AGV occupied over the preceding $K$ packets with the condition it occupies in epoch $e$; if the AGV has just entered a worse condition, $W_e$ is still dominated by shorter delays from the condition it left, depressing $\hat q_e^{\mathrm{CP}}$ below the level the new condition requires. The epochs immediately following a condition change are therefore the locus of coverage failure for CP under \eqref{eq:coverage}, even though marginal coverage across all epochs is preserved.

Localized CP (LCP) restores exchangeability within a bin by conditioning
each calibration window on the channel condition itself. For epoch $e$,
let $\mathcal{B}_e = \{b(t) : e(t) = e\}$ be the set of SINR bins
visited during epoch $e$, known at the epoch boundary from the pre-planned patrol schedule. For each $b \in \mathcal{B}_e$, let
$W^b_e$ be the $K$ most recent packets transmitted while in bin $b$,
drawn only from epochs prior to $e$:

\begin{equation}
\hat q_e^{\mathrm{LCP}} = \max_{b \in \mathcal{B}_e}\; \max_{\tau \in W^b_e} d_\tau.
\label{eq:lcp}
\end{equation}

$\hat q_e^{\mathrm{LCP}}$ is computed at the epoch boundary from
$\mathcal{B}_e$ and per-bin windows that use only observations strictly
before epoch $e$; it is then held fixed for the full epoch. Since $W^b_e$ contains only bin-$b$ history, exchangeability holds conditional on $b(t) = b$ for each $b \in \mathcal{B}_e$. By the conformal coverage lemma, this gives $\mathbb{P}(d_t \le \hat q^b_e \mid b(t) = b) \ge K/(K{+}1)$ for each
such bin, where $\hat q^b_e = \max_{\tau \in W^b_e} d_\tau$. Since
$\hat q_e^{\mathrm{LCP}} \ge \hat q^b_e$ for all $b \in \mathcal{B}_e$
by construction, coverage transfers by monotonicity:
\begin{equation}
\mathbb{P}\!\big(d_t \le \hat q_e^{\mathrm{LCP}} \mid b(t) = b\big)
  \ge \frac{K}{K+1}, \quad \forall\, b \in \mathcal{B}_e,
\label{eq:lcp-coverage}
\end{equation}
i.e.,\ per-bin coverage holds for \emph{every} packet in epoch $e$,
eliminating the cross-condition contamination that causes CP to
under-cover following a bin transition. Choosing $K$ so that $K/(K{+}1) \ge 1-\alpha$ (i.e., $K \ge (1-\alpha)/\alpha$) makes \eqref{eq:lcp-coverage} satisfy the per-bin requirement~\eqref{eq:coverage} for every packet in an epoch whose windows are full.
The guarantee~\eqref{eq:lcp-coverage} presumes $|W^b_e|=K$; while $0<|W^b_e|<K$ the partial-window maximum certifies only $|W^b_e|/(|W^b_e|{+}1)$ coverage, and before any history exists the offline-planned PDB is used. LCP stores only $MK\approx$4k delays and needs $O(MK)$ computation per epoch, negligible against CNC schedule re-synthesis. 
\section{Numerical Evaluations}
\label{sec:eval}
We perform the numerical evaluation using the AGV warehouse trace, produced by a two-stage simulation pipeline. In the first stage, Sionna RT~\cite{hoydis2023sionna} performs ray-tracing over a 3D warehouse geometry of $80 \times 60 \times 8$~m, modelling rack rows, forklift gaps, and ceiling height as reflecting surfaces. Scene surfaces use Sionna RT's built-in ITU-R P.2040 material presets, with the metallic racks acting as the dominant blockers that create the NLOS aisles. The AGV antenna is placed at 0.1~m and the ceiling-mounted gNB at 7.5~m. Ray-tracing yields a per-slot path-loss trace along the AGV's patrol path, which in the second stage drives an ns-3 5G-LENA~\cite{patriciello2019e2e} NR uplink simulation, producing the per-packet delay sequence $d_t$ of about 117k packets at a 10~ms period over the full patrol. Table~\ref{tab:params} lists the relevant simulation parameters.


\setlength{\tabcolsep}{4pt}
\begin{table}[t]
  \centering
  \footnotesize
  \caption{Simulation and evaluation parameters.}
  \label{tab:params}
  \begin{tabular}{ll}
    \toprule
    Warehouse floor & 80~m $\times$ 60~m $\times$ 8~m, single gNB \\
    Carrier freq.\ / bandwidth & 3.5~GHz / 20~MHz \\
    UE Tx power / noise figure & 13~dBm / 5~dB \\
    Numerology / TDD pattern & $\mu{=}0$ / 3DL--1S--1UL (5~ms) \\
    Packet interval / count & 10~ms / 117{,}299 \\
    Target coverage $1{-}\alpha$ & 99.9\% \\
    Window $K$ / epoch $\Delta$ & 999 / 2000~pkts (20~s) \\
    \bottomrule
  \end{tabular}
\end{table}

\begin{figure}[t]
  \centering
  \captionsetup[subfigure]{skip=0pt, belowskip=0pt}
  \begin{subfigure}{\columnwidth}
    \centering
    \includegraphics[width=0.80\columnwidth, height=4.2cm]{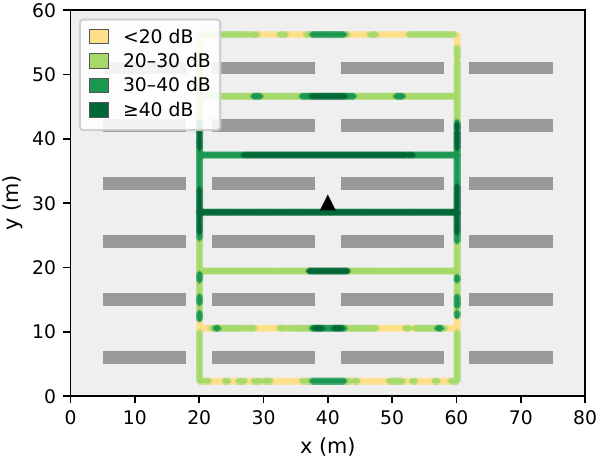}
    \caption{Floor plan: path shows the AGV patrol colored by
      SINR bin; triangle marks the position of the gNB.}
    \label{fig:scenario-a}
  \end{subfigure}
  \begin{subfigure}{\columnwidth}
    \centering
    \includegraphics[width=0.80\columnwidth, height=4.2cm]{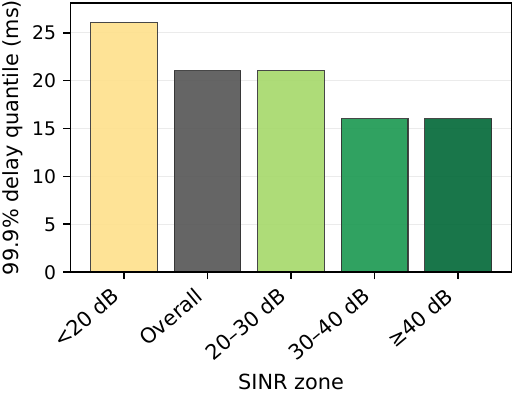}
    \caption{99.9\% delay quantile per SINR bin. Overall: pooled 99.9\% quantile (= Static PDB).}
    \label{fig:scenario-b}
  \end{subfigure}
  \caption{Warehouse scenario.}
  \label{fig:scenario}
\end{figure}

Fig.~\ref{fig:scenario-a} shows the AGV's patrol: a snake (boustrophedon) path that sweeps the warehouse aisle by aisle, ensuring the AGV repeatedly transitions between aisles with a clear line of sight (LOS) to the ceiling-mounted gNB and aisles where intervening rack rows block it (NLOS). This traversal makes the SINR strongly position-dependent: in LOS aisles the AGV sees the gNB directly and enjoys high SINR, whereas in NLOS aisles the metal rack rows attenuate and scatter the signal, driving SINR down and, at the far aisles, into the lowest bin. We partition the SINR range into four bins, $B_1$ (lowest, $<20$~dB), $B_2$ ($20$--$30$~dB), $B_3$ ($30$--$40$~dB), $B_4$ (highest, $>40$~dB). Fig.~\ref{fig:scenario-b} reports the 99.9\% delay quantile per bin and confirms the SINR-dependent tail behaviour of Section~\ref{ssec:delay-pdb}: the quantile grows from 16~ms in the high-SINR bins to 26~ms in $B_1$, since lower SINR raises the first-transmission failure probability and thus the number of HARQ retransmissions. 

\begin{figure}[t]
  \centering
  \includegraphics[width=0.80\columnwidth, height=5cm]{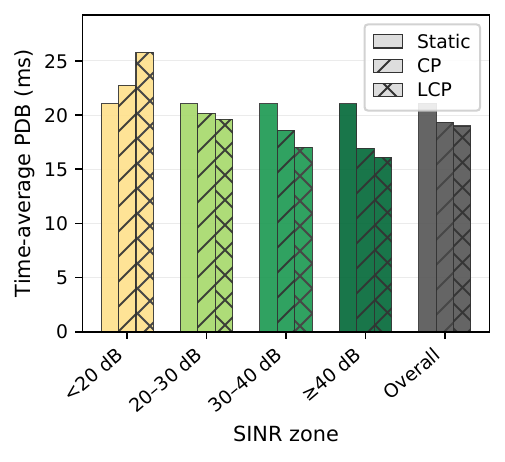}
  \caption{Time-average PDB per SINR bin
    ($\alpha{=}0.001$, $\Delta{=}2000$~pkts/20~s, $K{=}999$). Overall: average over all packets.}
  \label{fig:gates}
\end{figure}

As a baseline, Static sets a single fixed PDB for the entire patrol,
computed as the 99.9\% quantile of the \emph{full} delay trace
(i.e.,\ pooled across all SINR bins and positions) and applied
uniformly. CP and LCP use window $K{=}999$ and epoch
$\Delta{=}2000$ packets (20~s); for LCP, the gate at each epoch
boundary is the maximum of the conformal quantiles per-bin over all
bins $b \in \mathcal{B}_e$ visited during that epoch, determined
from the known patrol schedule. Fig.~\ref{fig:gates} reports the time-average PDB during the complete patrol; the
corresponding empirical coverage is given in Table~\ref{tab:coverage}. LCP is the only method that meets the 99.9\% target in every SINR bin,
including $B_1$, which is the bin with the heaviest delay tail, where both Static and CP fail the target, while also achieving the
lowest overall PDB of the three. The one trade-off is that LCP's PDB for $B_1$ is wider than Static's PDB, the cost of a per-bin window that must absorb that zone's rarer worst-case delays on its own rather than sharing slack with the other bins.

\begin{table}[t]
  \centering
   \vspace{2pt} 
\caption{Empirical coverage (\%) by method and SINR bin
    Bold entries fail the 99.9\% target. $N_b$ row gives packet counts.}
  \label{tab:coverage}
  \begin{tabular}{lccccc}
    \toprule
    Method & Overall & $B_1$ & $B_2$ & $B_3$ & $B_4$ \\
    \midrule
    Static & 99.95 & \textbf{99.65} & 99.99  & 100.00 & 100.00 \\
    CP    & 99.94 & \textbf{99.71} & 99.95  & 99.99  & 100.00 \\
    LCP   & 99.97 & 99.96          & 99.94  & 99.99  & 100.00 \\
    $N_b$ & 117{,}299 & 15{,}702 & 50{,}498 & 16{,}001 & 35{,}098 \\
    \bottomrule
  \end{tabular}
\end{table}

Overall, LCP is the only method that meets the 99.9\% target in every SINR bin. It reaches 99.96\% in the critical $B_1$ zone, where Static and CP fall to 99.65\% and 99.71\%, while reducing the mean PDB relative to Static. Static and CP satisfy coverage only marginally, at 99.95\% and 99.94\% overall, yet both miss the target in $B_1$.

\section{Conclusion}
\label{sec:conclusion}

We studied how to set the packet delay budget (PDB) adaptively in integrated TSN–5G networks, treating it as a quantile estimation problem with a hard reliability constraint. We proposed a conformal-prediction framework that updates the PDB at regular epochs from runtime delay observations, with no assumptions on the delay distribution. Our key finding is that condition-agnostic adaptation (CP) meets coverage only marginally and under-covers precisely in the low-SINR bins where a reliable bound matters most; the localized variant (LCP), which conditions its calibration window on the SINR bin, is the only method achieving the 99.9\% target in every bin while also tightening the reserved gate relative to static allocation. By curbing over-provisioning without sacrificing reliability guarantees, LCP improves resource utilization in TSN--5G networks. Future work will integrate the estimator with dynamic TSN schedule reconfiguration, extend coverage guarantees to multi-hop TSN paths, and validate the approach over repeated runs and more varied mobility patterns. We also plan to relax the assumption of a pre-planned patrol: for AGVs that deviate from their planned routes, trajectory prediction models could supply the set of SINR bins expected in the next epoch.

\bibliographystyle{ieeetr}
\bibliography{biblio}

\end{document}